\documentclass{iopjournal}

\usepackage{amsmath,amssymb,bm}
\usepackage{booktabs}
\usepackage{float}
\usepackage{tikz}
\usepackage{hyperref}

\graphicspath{{figures/}}

\newcommand{\ii}{\mathrm{i}}
\newcommand{\dd}{\mathrm{d}}
\newcommand{\Hh}{\mathrm{H}}
\newcommand{\diag}{\mathrm{diag}}

\makeatletter
\renewcommand\subsubsection{\@startsection{subsubsection}{3}{\z@}%
  {-3.25ex\@plus -1ex \@minus -.2ex}%
  {0.5ex \@plus .2ex}%
  {\reset@font\normalsize\itshape}}
\renewcommand\paragraph{\@startsection{paragraph}{4}{\z@}%
  {3.25ex \@plus1ex \@minus .2ex}%
  {0.5ex \@plus .2ex}%
  {\reset@font\normalsize\bfseries}}
\makeatother

\begin{document}

\articletype{Paper}

\title{PKURF All Domain FD-FEM-FD Coupling Method of ICRH}

\author{Pizhao Qin$^{1,a}$, Ziyu Wang$^{1,2,a,*}$, Yiting Yin$^{1}$, Changkun
Shao$^{1}$, Xiheng Jin$^{1}$, Chang Liu$^{1}$, Tieshuan Fan$^{1}$ and Baonian
Wan$^{2,\dagger}$}

\affil{$^{1}$State Key Laboratory of Nuclear Physics and Technology, School of
Physics, Peking University, Beijing 100871, China}

\affil{$^{2}$Institute of Plasma Physics, Chinese Academy of Sciences, Hefei
230031, China}

\affil{$^{a}$These authors contributed equally to this work.}

\affil{$^{*}$Corresponding author.}

\affil{$^{\dagger}$Corresponding author.}

\email{ziyuwangpku2002@gmail.com and bnwan@ipp.ac.cn}


\begin{abstract}
Full wave simulation in the ion cyclotron range of frequencies (ICRF) must represent a hot plasma whose dielectric tensor contains kinetic and nonlocal effects. It must also represent the edge plasma and the geometrically complex RF antenna and first wall so that the excitation, propagation, mode conversion and power absorption of the ICRF wave are captured over the computational domain. To meet this all domain requirement of ICRF full wave simulation, we propose a two-dimensional all domain finite difference-finite element-finite difference (FD-FEM-FD) domain decomposition method on the poloidal cross section. The domain is divided into the core and the region outside the plasma edge; the core is discretized by finite differences and coupled to the outside region discretized by finite elements. The two computational domains assemble their matrices independently, and a global matrix equation containing the electric field unknowns of the entire computational domain is formed by imposing continuity of the tangential electric field at the coupling interface. Rectangular and circular cross section benchmarks are used to verify the feasibility of the method, and an EAST experimental device configuration is used to examine the method's validity. The results indicate that the coupled method reproduces the all domain wave field extending from the antenna and first wall through the edge plasma into the core, and resolves, at the resonance layer, the field structure of mode conversion from the ion cyclotron wave (ICW) to the ion Bernstein wave (IBW). The framework combines the efficiency and accuracy of finite differences on the regular core grid with the adaptability of finite elements to the first wall and antenna. This method provides a new all domain coupling algorithm for the core region and the region outside the plasma edge in a tokamak.
\end{abstract}

\section{Introduction}

Waves in the ion cyclotron range of frequencies (ICRF) are widely used to heat
fusion plasmas \cite{perkins1977}. Ion cyclotron resonance heating (ICRH)
involves electromagnetic wave propagation in a multispecies
finite temperature plasma with a nonuniform magnetic field. In the core, the hot plasma dielectric tensor, which contains
kinetic and nonlocal effects, determines the wave propagation, mode
conversion and absorption \cite{brambilla1999,jaeger2001}. The edge plasma,
radio frequency (RF) sheaths, the first wall and antenna parameters also
affect the wave propagation. Outside the plasma edge, in contrast, the
first wall, antenna structure and associated parameters make the
simulation boundary depart from regular flux surfaces. The scrape-off layer (SOL) and RF sheaths between the antenna and the plasma, along with the antenna near field, determines whether the fast wave launched by the antenna can reach the plasma edge and thereby enter the core \cite{myra2021,zhang2022}. In a three-dimensional
device, density perturbations and gradients in the antenna near field
change the plasma impedance, reflection and power coupling. At the same time, the changes in
the antenna near field in turn affect the edge plasma
\cite{zhang2022,li2024}. A strong parallel electric field near the wall can also drive an RF sheath, and the excitation of this sheath is strongly influenced by the
magnetic field configuration and antenna geometry. The DC sheath potential produced by sheath rectification accelerates ions towards the wall, causing boundary sputtering and impurity generation, edge power dissipation, local hot spots and damage to the
material structure\cite{myra2021,dippolito2011}. Variations in the sheath
potential also drive $E\times B$ convection, further increasing sputtering
and power dissipation \cite{myra2021,dippolito2011}. Furthermore, nonlinear processes driven by ICRF also exist at the edge. Mode conversion of the fast wave to an ion Bernstein wave (IBW)
depends on the spatial distributions of the dielectric tensor and the density
gradient \cite{brambilla1999}. Specifically, parametric decay can be accompanied by ion heating at the edge\cite{rost2002}, and the ponderomotive force can affect
the motion of the edge plasma \cite{myra1987}. Density perturbations
associated with edge localized modes (ELMs) change RF wave propagation and
power deposition~\cite{zhang2022}. Meanwhile, SOL turbulence can scatter RF waves~\cite{zhang2022}, and the resulting RF-driven convection in turn affects the turbulence~\cite{li2024}. These phenomena collectively suggest that to accurately determine whether the experimentally observed changes in antenna impedance matching and wave power deposition arise from the source geometry, the edge profiles, or the core dielectric tensor, a simultaneous and reliable description of the antenna near field, edge wave propagation, and the core wave field is essential. Extending the structured core grid into the edge region makes it difficult to represent the fine-scale structures in the SOL plasma and the complex geometry of the ICRF antenna. On the other hand, solving the problem solely in the edge region fails to capture mode conversion and $k_{\parallel}$ effects in the core at the same time, and therefore cannot reproduce the resulting Landau damping and Doppler broadening of the ion cyclotron resonance. Consequently, we need to couple the core and edge descriptions within a single Maxwell system.

The two mainstream types of ICRF full wave codes have developed in a complementary manner, with each having its distinct limitations. A key feature of core solvers is their accurate modelling of a comprehensive range of hot plasma kinetic effects. TORIC solves the wave equation using radial
finite elements and poloidal and toroidal spectral expansions. It uses a
second-order finite Larmor radius (FLR) expansion of the global kinetic
dielectric tensor integral to describe propagation, mode conversion and
absorption \cite{brambilla1999}. LEMan also combines radial finite elements
with poloidal and toroidal spectral expansions, and treats parallel
dispersion iteratively in ICRF calculations \cite{mellet2011}. EVE uses
the same discretization as LEMan
but formulates the wave problem using a Hamiltonian variational functional \cite{dumont2009}. The high-order
spectral method in AORSA directly handles a more complete kinetic
dielectric tensor and resolves short wavelength structures such as IBWs
\cite{jaeger2001}. These codes rely on poloidal and toroidal spectral expansions in flux coordinates
based on nested flux surfaces. Such expansions restrict the computational domain
to regular flux surfaces and are not suited to asymmetric geometries; the
detailed antenna geometry, regions with open field lines and the irregular first
wall therefore usually require simplification \cite{zhang2022,shiraiwa2017}.

Edge solvers complement the core solvers by employing highly flexible unstructured meshes, such as triangular meshes, to place the SOL, antenna, and first wall within a single computational domain. RAPLICASOL uses a finite element discretization based on COMSOL with tetrahedral meshes for the vacuum and plasma near the antenna. It represents the plasma with a cold plasma dielectric tensor and uses a perfectly matched layer (PML) to truncate the computational domain, thus simulating only the localized region near the antenna \cite{tierens2019}. Petra-M is a three-dimensional full wave framework built on the MFEM finite element library \cite{shiraiwa2017epj} and has incorporated nonlinear impedance boundary conditions for the rectified RF sheath into its wave field solver \cite{shiraiwa2023}. However, this superior geometric capability comes at the cost of simplified physics: RAPLICASOL does not simulate the core plasma itself, but primarily the ICRF wave propagation in the antenna and edge plasma \cite{tierens2019}; Petra-M's reported three-dimensional all domain cases use a cold plasma dielectric model \cite{shiraiwa2023}; and FEMIC employs a two-dimensional axisymmetric finite element discretization \cite{vallejos2019}, which can only approximate the perpendicular dispersion of the fast wave. To address this, P. A. Vallejos Olivares later proposed using fixed-point iteration in a wavelet basis to successively add dispersion effects into the wave equation, but only in one dimension \cite{vallejos2019thesis}.

Recently, we have developed PKURF, which uses a finite difference discretization in toroidal coordinates and in $(R,Z)$ coordinates \cite{wu2025}. It describes the kinetic effects
of the hot core plasma accurately and efficiently. However, the structured
finite difference grid has limited flexibility in representing complex
geometry. 

Consequently, solving the core and edge problems independently directly limits
quantitative and self-consistent studies of ICRF physics across the entire computational domain.

To address this problem, several computational approaches integrate both core physics and edge
geometry. HIS-TORIC uses domain decomposition with the spectral method code TORIC
in the core to capture kinetic effects and a finite element
solver based on COMSOL with a cold plasma model at the edge to accommodate asymmetries in
the SOL and the antenna geometry. The method imposes boundary
conditions for individual poloidal and toroidal Fourier modes and obtains
the modal solutions on the two sides independently. It then applies
interface continuity to determine the coefficients of the modal
superposition and reconstructs the complete solution. However, this procedure
requires the interface to lie on a flux surface that admits a Fourier expansion,
and it does not solve the electric field over the entire computational domain within a single equation \cite{shiraiwa2017}. TOPICA represents the plasma loading of the
antenna by an equivalent surface impedance and matches the fields
at the interface between the plasma and the vacuum \cite{lancellotti2006}. VSim uses the
finite-difference time-domain (FDTD) method to model the C-Mod and ITER RF
antennas. It represents curved surfaces with cut-cell elements, whose short edges
and small areas restrict the explicit time step
\cite{jenkins2015,dey1997}. Studies of hybrid FDTD--FEM schemes and domain
decomposition further indicate that stable Maxwell interfaces require compatible trace
spaces, discrete inner products and flux feedback. Pointwise interpolation
of the fields alone is insufficient
\cite{rylander2000,eriksson2018,rylander2002,jaskowiec2023}. These studies provide important insights into hybrid discretization. However, combining efficient core finite differences
with an edge finite element mesh that represents complex geometry in a
single frequency domain Maxwell system with a stable interface remains an
open problem.

Therefore, the numerical problem addressed here is to construct a coupling between
efficient structured finite differences in the core and finite elements
that conform to complex edge geometry within a single frequency domain Maxwell
system. The coupling must exchange physically consistent tangential fields
and weak fluxes while preserving interface stability
\cite{eriksson2018,gassner2013}.

We develop a two-dimensional mode FD-FEM-FD coupling
for Maxwell's equations. The computational domain consists of a core and an
edge linked by a summation-by-parts (SBP) layer. The core
interior uses a nine point finite difference stencil in strong form and
retains the second-order FLR expansion of the global kinetic dielectric
tensor integral \cite{wu2025}. We discretize the edge on a conformal
triangular mesh with the Petra-M finite element weak form \cite{shiraiwa2017epj,jin1993}.
N\'ed\'elec edge elements represent the in-plane electric field and $H^1$
nodal elements represent the toroidal electric field
\cite{jin1993,nedelec1980}. Coupling the two discretizations in both directions
across the node layer next to the inner interface (the nine point difference/SBP
interface) improves numerical stability at the
coupling surface while preserving the efficiency of the nine point scheme. The
core and edge subdomains use separate electric field unknowns. They
share a trace space defined by oriented line integrals along the interface
edges and toroidal nodal traces. A Lagrange multiplier explicitly enforces
trace continuity, and the resulting coupled system is a saddle-point
problem \cite{benzi2005}; the multiplier enters the two sets of equations
with opposite signs, providing weak flux feedback
\cite{gassner2013}. We first verify the method on a rectangular interface
benchmark and a circular cross section benchmark, and then apply it to an
EAST configuration.
 
We organize the remainder of this paper as follows.
Section~\ref{sec:model} presents the mathematical model and numerical
implementation, including the subdomain discretizations, the geometry of curved interfaces, the common trace space, the global
coupling matrix equation and the field comparison metrics.
Section~\ref{sec:benchmarks} discusses the rectangular and circular
cross section benchmarks. Section~\ref{sec:east} presents a simulation scenario using the EAST configuration. Section~\ref{sec:conclusions} discusses the accuracy,
limitations and scope of the method and summarizes the work.

\section{Mathematical model and numerical implementation}
\label{sec:model}
\setcounter{secnumdepth}{4}

To make the internal structure of this section easier to follow, we provide the tree diagram below, which summarizes the organization of the section.

\begin{center}
\resizebox{0.80\textwidth}{!}{%
\begin{tikzpicture}[
  root/.style={draw,rounded corners,fill=blue!8,align=center,inner sep=4pt},
  branch/.style={draw,rounded corners,fill=gray!8,align=left,inner sep=3pt},
  leaf/.style={draw,rounded corners,fill=white,align=left,inner sep=2pt,font=\scriptsize},
  every node/.style={font=\footnotesize}
]
\node[root] (root) at (0,0) {2 Mathematical model and\\numerical implementation};
\node[branch] (s21) at (5.4,2.7) {2.1 Frequency domain\\Maxwell equation};
\node[branch] (s22) at (5.4,1.35) {2.2 Subdomain\\discretizations};
\node[branch] (s23) at (5.4,0.0) {2.3 Curved interface\\geometry};
\node[branch] (s24) at (5.4,-1.35) {2.4 Common trace space\\and coupling};
\node[branch] (s25) at (5.4,-2.7) {2.5 Field comparison\\metrics};
\node[leaf] (s221) at (10.8,2.45) {2.2.1 Nine point finite\\differences and SBP layer};
\node[leaf] (s222) at (10.8,1.63) {2.2.2 FLR2 discretization};
\node[leaf] (s223) at (10.8,0.82) {2.2.3 Nine point--SBP\\interface};
\node[leaf] (s224) at (10.8,0.00) {2.2.4 Finite element\\discretization};
\draw[thin] (root.east) -- (s21.west);
\draw[thin] (root.east) -- (s22.west);
\draw[thin] (root.east) -- (s23.west);
\draw[thin] (root.east) -- (s24.west);
\draw[thin] (root.east) -- (s25.west);
\draw[thin] (s22.east) -- (s221.west);
\draw[thin] (s22.east) -- (s222.west);
\draw[thin] (s22.east) -- (s223.west);
\draw[thin] (s22.east) -- (s224.west);
\end{tikzpicture}}
\end{center}

\subsection{Frequency domain Maxwell equation for a single toroidal mode}

We consider the frequency domain Maxwell equation for a single toroidal
mode under the axisymmetric approximation of a tokamak. Expanding the
fields in toroidal Fourier harmonics and selecting the toroidal mode number
$n$ yields the electric field
\begin{equation}
E(R,Z,\varphi)=E_{n}(R,Z)\,e^{\ii n\varphi}.
\end{equation}
Here $E_{n}$ is the complex amplitude of the toroidal mode.
For this toroidal mode, the problem reduces to the frequency domain
Maxwell equation on the $(R,Z)$ cross section.
\begin{equation}
\nabla_{n}\times(\nabla_{n}\times
E_{n})-k_{0}^{2}\,\varepsilon_{r}(R,Z)\,E_{n}=\ii\omega\mu_{0}J_{n}.
\label{eq:maxwell}
\end{equation}
Here $k_{0}=\omega/c$, $\varepsilon_{r}$ is the spatially varying complex
anisotropic relative dielectric tensor, $J_{n}$ is the antenna
current density, and $\mu_{0}$ is the vacuum permeability.

To represent both the hot plasma dielectric tensor of the core and the
complex geometry of the edge, we divide the computational domain into a core
finite difference subdomain on a structured $(R,Z)$ grid and an edge
finite element subdomain on an unstructured triangular mesh. The core uses
a nine point difference stencil and a narrow SBP layer near the interface
\cite{strand1994,mattsson2004}. The edge uses a finite element
discretization based on Petra-M. The degrees of freedom on the two sides have different
orderings and belong to different function spaces. Therefore, we couple them through
a common interface trace space on the shared boundary of the two
subdomains.
\begin{equation}
\Gamma=\partial\Omega_{c}\cap\partial\Omega_{e}.
\end{equation}
Here $\Omega_{c}$ and $\Omega_{e}$ denote the core and edge subdomains,
respectively, and $\Gamma$ denotes their common boundary; it consists of the
points shared by $\partial\Omega_{c}$ and $\partial\Omega_{e}$.
Equation~(\ref{eq:maxwell}) applies in each subdomain. The core uses
the nine point difference strong form and the SBP layer near the interface. The edge
uses a N\'ed\'elec/$H^1$ finite element weak form. Continuity of the common
tangential electric field trace and feedback from a Lagrange multiplier
couple the two subdomain equations.

\subsection{Subdomain discretizations}

\subsubsection{Nine point finite differences and the core SBP layer}

\begin{figure}[H]
\centering
\begin{tikzpicture}[scale=1.0,every node/.style={font=\scriptsize}]
\node[circle,fill=blue!70,inner sep=1.7pt] (n00) at (0,0) {};
\node[circle,fill=blue!70,inner sep=1.7pt] (n10) at (1.5,0) {};
\node[circle,fill=blue!70,inner sep=1.7pt] (n20) at (3.0,0) {};
\node[circle,fill=blue!70,inner sep=1.7pt] (n01) at (0,1.5) {};
\node[circle,fill=red!80,inner sep=2.6pt] (c) at (1.5,1.5) {};
\node[circle,fill=blue!70,inner sep=1.7pt] (n21) at (3.0,1.5) {};
\node[circle,fill=blue!70,inner sep=1.7pt] (n02) at (0,3.0) {};
\node[circle,fill=blue!70,inner sep=1.7pt] (n12) at (1.5,3.0) {};
\node[circle,fill=blue!70,inner sep=1.7pt] (n22) at (3.0,3.0) {};
\node at (1.5,1.95) {$(i,j)$};
\node at (0,-0.80) {$(i-1)$};
\node at (1.5,-0.80) {$i$};
\node at (3.0,-0.80) {$(i+1)$};
\node[anchor=east] at (-0.3,0) {$(j-1)$};
\node[anchor=east] at (-0.3,1.5) {$j$};
\node[anchor=east] at (-0.3,3.0) {$(j+1)$};
\draw[dashed,gray] (-0.60,-0.60) rectangle (3.60,3.60);
\draw[->,thin] (3.9,1.5) -- (4.6,1.5) node[right] {$R$};
\draw[->,thin] (3.9,1.5) -- (3.9,2.2) node[above] {$Z$};
\end{tikzpicture}
\caption{Nine point stencil on the $(R,Z)$ grid. The filled circles mark the nine
grid nodes; the red point is the center node $(i,j)$, whose derivative uses the
eight surrounding nodes. The indices $i$ and $j$ are radial and vertical,
respectively.}
\label{fig:ninepoint}
\end{figure}
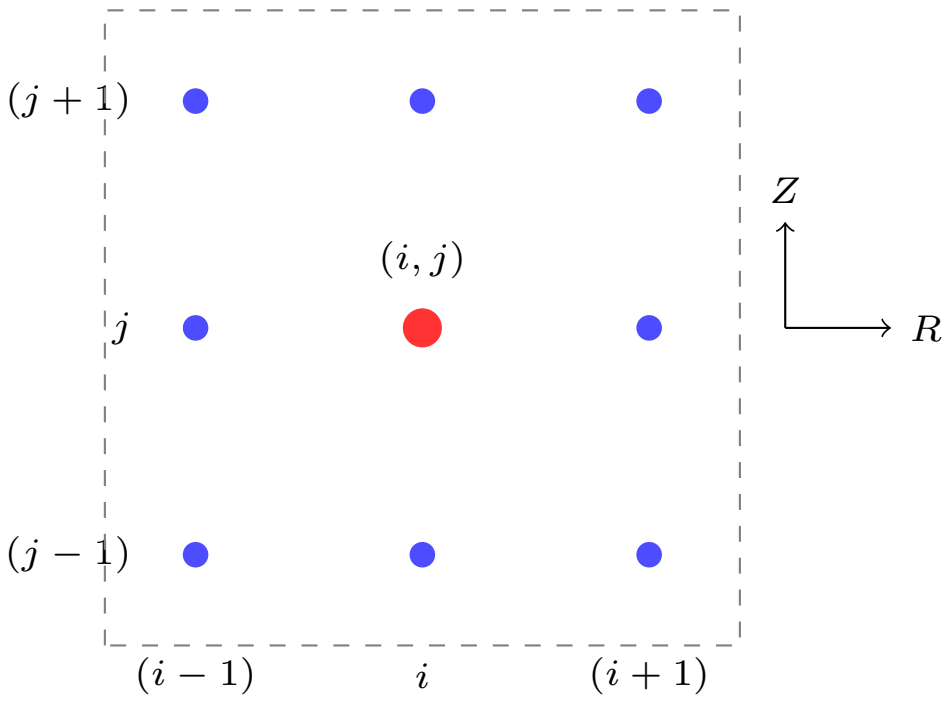

The core computes all three electric field components on a structured
$(R,Z)$ grid. The nine point difference stencil approximates the strong form in the
interior. The SBP layer supplies a discrete natural boundary term, which we
pair with the finite element weak form at the core--edge interface.
Figure~\ref{fig:ninepoint} shows the nine point stencil around a grid node.

\paragraph{One-dimensional operators for the narrow SBP layer}
For a fixed toroidal mode $n$, we take the inner product of
Eq.~(\ref{eq:maxwell}) with the complex conjugate test field $v^{*}$ in
the edge finite element subdomain. Integrating over the toroidal angle and
dividing by $2\pi$ reduces the volume integral to the $(R,Z)$ cross section with measure
$R\,\dd R\,\dd Z$. Integration by parts of the curl--curl term yields the
volume and boundary integrals of the finite element weak form. For example, in the
edge subdomain, the weak form for a complex vector test field $v$ is
\begin{equation}
a_{curl}(v,E)+a_{mass}(v,E)+b_{\Gamma,e}(v,E)=\ell_{J}(v).
\end{equation}
The first two terms on the left-hand side are the curl and dielectric volume integrals, respectively.
$\ell_{J}$ represents the action of the antenna source on the test field. The third term, $b_{\Gamma,e}$, is the natural
boundary term. With $\hat{n}_{e}$ the outward unit normal of
$\Omega_{e}$, we write this term on the core--edge interface $\Gamma$ as
\begin{equation}
b_{\Gamma,e}(v,E)=\int_{\Gamma}v^{*}\cdot\left[\hat{n}_{e}\times(\nabla_{n}\times
E)\right]R\,\dd s.
\end{equation}

The finite difference side must retain an oriented boundary term
alongside its discrete volume term to balance the finite element
interface contribution. In the following, we show how the SBP construction derives this term from the discrete derivative on a one-dimensional interval. On $[a,b]$,
let $h=(b-a)/(N-1)$ be the spacing between $N$ nodes.
\begin{equation}
x_{i}=a+(i-1)h,\quad i=1,\cdots,N.
\end{equation}
The composite trapezoidal rule defines the discrete inner product of a trial
function $u$ and a test function $v$. Here, $u$ and $v$ also denote their respective nodal vectors, and we collect the quadrature weights in the diagonal norm matrix $\mathsf{H}$.
\begin{equation}
\int_{a}^{b}v^{*}u\,\dd x\approx
v^{\Hh}\mathsf{H}u=h\left(\frac{v_{1}^{*}u_{1}+v_{N}^{*}u_{N}}{2}+\sum_{i=2}^{N-1}v_{i}^{*}u_{i}\right).
\end{equation}
\begin{equation}
\mathsf{H}=h\,\diag\left(\frac{1}{2},1,\ldots,1,\frac{1}{2}\right).
\label{eq:trap}
\end{equation}
The continuous first derivative satisfies the integration by parts relation
\begin{equation}
\int_{a}^{b}\left[v^{*}u'+(v')^{*}u\right]\dd x=v^{*}(b)u(b)-v^{*}(a)u(a).
\label{eq:ibp1}
\end{equation}
We approximate the first derivative by $D_{1}$ and the integral by $\mathsf{H}$, and require the discrete analogue of
Eq.~(\ref{eq:ibp1}) to hold for arbitrary nodal vectors.
The boundary evaluation matrix $\mathsf{B}$ extracts the endpoint values.
\begin{equation}
v^{\Hh}\mathsf{H}D_{1}u+(D_{1}v)^{\Hh}\mathsf{H}u=v^{\Hh}\mathsf{B}u=-v_{1}^{*}u_{1}+v_{N}^{*}u_{N}.
\end{equation}
\begin{equation}
\mathsf{B}=\diag(-1,0,\cdots,0,1)
\end{equation}
Since the test and trial vectors are arbitrary, this yields the matrix form
of the first-order SBP property \cite{strand1994}
\begin{equation}
\mathsf{H}D_{1}+D_{1}{}^{\Hh}\mathsf{H}=\mathsf{B}.
\label{eq:sbp1}
\end{equation}

We construct $D_1$ with centred differences at interior nodes and
one-sided differences at the endpoints to satisfy Eq.~(\ref{eq:sbp1}).
\begin{equation}
(D_{1}u)_{1}=\frac{u_{2}-u_{1}}{h},\quad(D_{1}u)_{i}=\frac{u_{i+1}-u_{i-1}}{2h},\quad(D_{1}u)_{N}=\frac{u_{N}-u_{N-1}}{h}.
\end{equation}
Here $2\le i\le N-1$. By substituting these stencils and the trapezoidal
weights of Eq.~(\ref{eq:trap}) into Eq.~(\ref{eq:sbp1}), we verify the first
derivative SBP identity for $D_1$.

Integrating a continuous second derivative by parts yields the interior
gradient integral and two endpoint terms.
\begin{equation}
\int_{a}^{b}v^{*}u''\,\dd x=-\int_{a}^{b}(v')^{*}u'\,\dd
x+v^{*}(b)u'(b)-v^{*}(a)u'(a).
\end{equation}
To realize the integration-by-parts relation in discrete form, we approximate the second derivative by $D_{2}$, the first derivative at the endpoints by $S_{\mathrm{e}}$, and the gradient volume term by $A$~\cite{mattsson2004}. The resulting discrete integration-by-parts relation is:
\begin{equation}
v^{\Hh}\mathsf{H}D_{2}u=-v^{\Hh}Au+v^{\Hh}\mathsf{B} S_{\mathrm{e}} u.
\label{eq:sbp2}
\end{equation}
To approximate the gradient between neighbouring nodes we take
$(Gu)_{i}=(u_{i+1}-u_{i})/h$. The discrete form of the interior gradient
integral is
\begin{equation}
v^{\Hh}Au=h(Gv)^{\Hh}(Gu),\quad A=hG^{\Hh}G=A^{\Hh}\succeq0.
\label{eq:sbpenergy}
\end{equation}
Setting $v=u$ makes Eq.~(\ref{eq:sbpenergy}) a weighted sum of squared
slopes between neighbouring nodes, so it is nonnegative. We approximate the endpoint derivatives using three point one-sided stencils. The other rows of $S_{\mathrm{e}}$
are zero. We write the two endpoints as
\begin{equation}
(S_{\mathrm{e}}u)_{1}=\frac{-3u_{1}+4u_{2}-u_{3}}{2h},\quad(S_{\mathrm{e}}u)_{N}=\frac{u_{N-2}-4u_{N-1}+3u_{N}}{2h}.
\end{equation}
Because Eq.~(\ref{eq:sbp2}) holds for every test vector, $A$ and $S_{\mathrm{e}}$
determine $D_{2}$ once the gradient energy and endpoint derivatives are specified.
\begin{equation}
D_{2}=\mathsf{H}^{-1}(-A+\mathsf{B} S_{\mathrm{e}}).
\label{eq:d2}
\end{equation}
Substituting $A$ from Eq.~(\ref{eq:sbpenergy}) and the endpoint
derivatives of $S_{\mathrm{e}}$ into Eq.~(\ref{eq:d2}) yields the second-derivative
stencils at the first node, the interior nodes and the last node.
\begin{equation}
\begin{aligned}
(D_{2}u)_{1}&=\frac{u_{1}-2u_{2}+u_{3}}{h^{2}},\quad(D_{2}u)_{j}=\frac{u_{j-1}-2u_{j}+u_{j+1}}{h^{2}},\\
(D_{2}u)_{N}&=\frac{u_{N-2}-2u_{N-1}+u_{N}}{h^{2}},\quad2\le j\le N-1.
\end{aligned}
\end{equation}
Equation~(\ref{eq:sbp2}) splits the weighted second derivative into an
interior gradient term and an oriented endpoint term. Next, we extend these two contributions to the two-dimensional Maxwell equation.

\begin{figure}[htbp]
\centering
\includegraphics[width=0.8\textwidth]{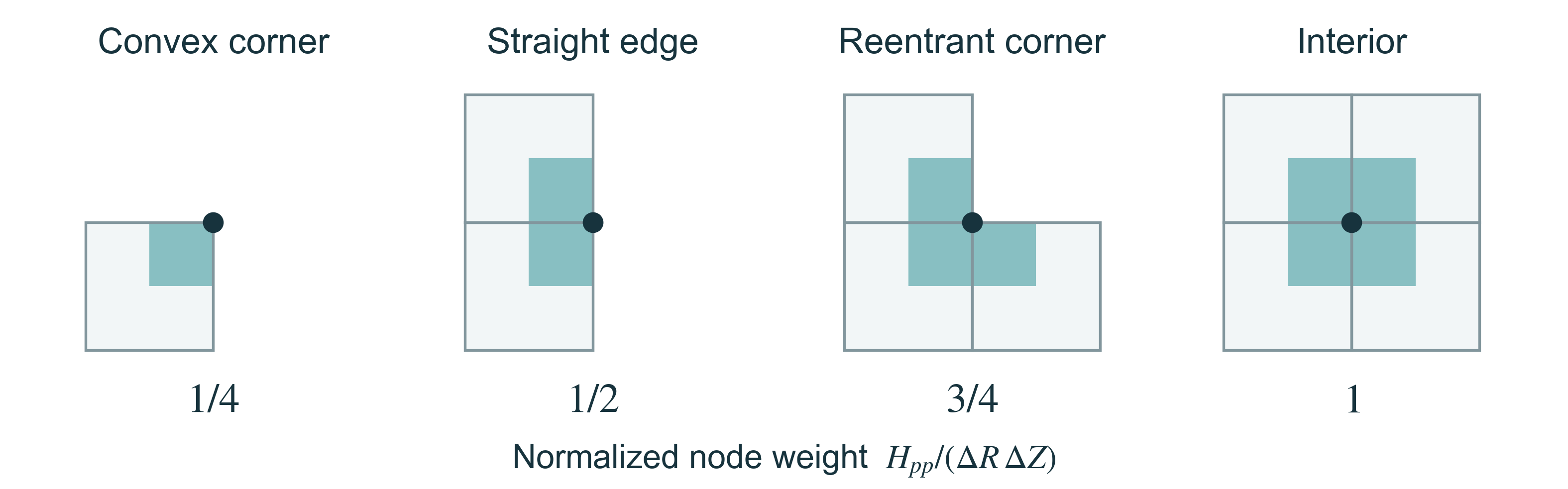}
\caption{Nodal quadrature for the two-dimensional SBP operator. The shaded
regions mark the portions of the surrounding cells assigned to each marked
node.}
\label{fig1}
\end{figure}

\paragraph{Two-dimensional SBP operators}
\label{sec:sbp2d}
On a rectangular grid, we extend the one-dimensional quadrature and derivative operators
to the cross section using tensor products. Let $\mathsf{H}_{R}$ and $\mathsf{H}_{Z}$ denote the
one-dimensional quadrature matrices, $D_{1}^{R}$ and $D_{1}^{Z}$ the
first derivative matrices, and $I_{R}$ and $I_{Z}$ the corresponding
identity matrices. We write the two-dimensional quadrature and derivative matrices
as
\begin{equation}
\mathsf{H}=\mathsf{H}_{R}\otimes \mathsf{H}_{Z},
\end{equation}
\begin{equation}
D_{R}=D_{1}^{R}\otimes I_{Z},\quad D_{Z}=I_{R}\otimes D_{1}^{Z}.
\end{equation}
For a layer following a curved contour, the layer consists of
complete rectangular cells of the structured grid. Applying the trapezoidal rule in both directions
assigns $\Delta R\,\Delta Z/4$ from each cell to each corner. The nodal
weight $\mathsf{H}_{pp}$ sums the contributions from all cells incident on node $p$
(Fig.~\ref{fig1}).

At a node, we average the neighbouring edge differences with weights
proportional to the number of cells that share each edge. At the re-entrant
corner in Fig.~\ref{fig1}, the left edge belongs to two cells and the right
edge to one; the radial derivative is
\begin{equation}
(D_{R}u)_{p}=\frac{2(u_{p}-u_{-})+(u_{+}-u_{p})}{3\Delta R}.
\end{equation}
Here $u_{-}$ and $u_{+}$ are the neighbouring values to the left and
right. When two cells share the edge on each side, the formula reduces
to a centred difference. The vertical derivative follows from the
same construction on vertical edges.

In the cellwise SBP identity, the two contributions of every shared edge
cancel because the outward normals are opposite. The remaining
contributions from exposed edges form the two-dimensional boundary matrix
$\mathsf{B}_{d}$.
\begin{equation}
\mathsf{H}D_{d}+D_{d}{}^{\Hh}\mathsf{H}=\mathsf{B}_{d},\quad d\in\{R,Z\}.
\end{equation}
In addition, to recover the cylindrical volume measure $R\,\dd R\,\dd Z$, we multiply
the nodal weights on the cross section by the local major radii
$\mathcal{R}=\diag(R_{p})$.
\begin{equation}
W=\mathsf{H}\mathcal{R},\quad W_{pp}=\mathsf{H}_{pp}R_{p}.
\end{equation}
Correspondingly, the interface measure is $R\,\dd s$, where $s$ is arc length
on the poloidal cross section.

\paragraph{Weak form of the curl--curl operator}
For the double curl in Eq.~(\ref{eq:maxwell}), let $\Omega_{S}$ be the SBP layer,
$\hat{n}_{S}$ its outward normal, $v$ the test field and $\mathcal{F}=\nabla_{n}\times E$ the
inner curl. By testing the outer curl with the cylindrical
weight on the poloidal cross section and integrating by parts, we obtain
\begin{equation}
\int_{\Omega_{S}}v^{*}\cdot(\nabla_{n}\times \mathcal{F})\,R\,\dd R\,\dd
Z=a_{curl}(v,E)+\int_{\partial\Omega_{S}}v^{*}\cdot[\hat{n}_{S}\times \mathcal{F}]\,R\,\dd s.
\end{equation}
\begin{equation}
a_{curl}(v,E)=\int_{\Omega_{S}}(\nabla_{n}\times v)^{*}\cdot(\nabla_{n}\times
E)\,R\,\dd R\,\dd Z.
\label{eq:acurl}
\end{equation}

Consider, for example, the radial component of the double curl,
$(\nabla_{n}\times \mathcal{F})_{R}=-\partial_{Z}\mathcal{F}_{\varphi}+(\ii n/R)\mathcal{F}_{Z}$.
By integrating the first term by parts along $Z$ and substituting
$\mathcal{F}_{\varphi}=\partial_{Z}E_{R}-\partial_{R}E_{Z}$, we obtain the volume integral of
the weak form
\begin{equation}
\int_{\Omega_{S}}(\partial_{Z}v_{R})^{*}\left[\partial_{Z}E_{R}-\partial_{R}E_{Z}\right]R\,\dd
R\,\dd Z.
\end{equation}
We approximate the second derivatives $\partial^{2}/\partial R^{2}$ and
$\partial^{2}/\partial Z^{2}$ in the strong form with
$D_{2}$. By separating the endpoint terms using Eq.~(\ref{eq:sbp2}), we obtain the weak form volume matrix as
\begin{equation}
A=\mathsf{H}(-D_{2})+\mathsf{B} S_{\mathrm{e}}=\Delta Z\,G^{\Hh}G.
\end{equation}
In two dimensions, $G_{Z}$ computes the difference quotient on each
vertical grid edge. The planar edge weight $\mathsf{H}_{e}$ sums the contributions
of the incident cells according to the rule in Section~\ref{sec:sbp2d}.
Each cell assigns half of its area, $\Delta R\,\Delta Z/2$, to each of
its two vertical edges. With $R_{e}$ the major radius at the edge
midpoint, the vertical gradient matrix is
\begin{equation}
K_{Z}=G_{Z}^{\Hh}\diag(\mathsf{H}_{e}R_{e})G_{Z}.
\end{equation}
The mixed term uses the nodal derivative matrices $D_{Z}$ and $D_{R}$ and
the cylindrical weights $W$, and is equal to $-D_{Z}^{\Hh}WD_{R}$. The radial
gradient matrix $K_{R}$ follows the same edge construction along $R$. For
the toroidal field, the radial derivative in the curl is
$R^{-1}\partial_{R}(R\,\cdot)$. The two inverse-radius factors in the
gradient pairing change the edge weight from $\mathsf{H}_{e}R_{e}$ to $\mathsf{H}_{e}/R_{e}$,
so that the radial gradient matrix is
\begin{equation}
K_{R\varphi}=(G_{R}\mathcal{R})^{\Hh}\diag\!\left(\frac{\mathsf{H}_{e}}{R_{e}}\right)(G_{R}\mathcal{R}).
\end{equation}
Appendix~A gives the component matrices. Sections~\ref{sec:inner}
and~\ref{sec:trace} treat the natural boundary contributions at the
inner interface (nine point difference/SBP) and the outer interface (SBP/finite element), respectively. The dielectric term uses
the same cylindrically weighted inner product.
\begin{equation}
a_{mass}(v,E)=-k_{0}^{2}\int_{\Omega_{S}}v^{*}\cdot\varepsilon_{r}E\,R\,\dd
R\,\dd Z.
\label{eq:mass}
\end{equation}

\paragraph{Matching the cold curl discretizations of the nine point difference
interior and the SBP layer}
The strong form nine point difference stencil and the SBP stencil treat the same continuous term slightly
differently at a given node. To eliminate this discrepancy, we adjust
the nine point difference coefficients to match the SBP form.

For example, the radial equation contains
$(\ii n/R)\,R^{-1}\partial_{R}(Ru)$ with $u=E_{\varphi}$. The nine point difference
stencil first expands $R^{-1}\partial_{R}(Ru)$ as $\partial_{R}u+u/R$ and
then approximates $\partial_R u$ by the centred first difference $D_R^{0}$.
The SBP stencil applies $D_R^{0}$ to $Ru$ and then divides by the
nodal radius. The resulting interior operators are
\begin{equation}
L_{R\varphi}^{9}u=\frac{\ii
n}{R_{i}}\left[D_{R}^{0}u+\frac{u}{R_{i}}\right],\quad
L_{R\varphi}^{\mathrm{SBP}}u=\frac{\ii
n}{R_{i}}\left[\frac{1}{R_{i}}D_{R}^{0}(Ru)\right].
\end{equation}
On a uniform radial grid, if $h_{R}=\Delta R$ then $R_{i\pm1}=R_{i}\pm h_{R}$.
Substituting these relations into $[D_{R}^{0}(Ru)]_{i}$, we obtain
\begin{equation}
[D_{R}^{0}(Ru)]_{i}=R_{i}(D_{R}^{0}u)_{i}+\frac{u_{i-1}+u_{i+1}}{2}.
\end{equation}
With $\ii n/R_{i}$ factored out, the nine point difference stencil places the
$1/R_{i}$ radius coefficient at node $i$. The SBP stencil splits it
equally between nodes $i-1$ and $i+1$. The last row of Table~\ref{tab:coeff} lists the difference between the SBP and nine point difference coefficients.
\begin{table}[htbp]
\caption{Radial derivative coefficients at the re-entrant corner for the nine point difference and SBP stencils.}
\label{tab:coeff}
\centering
\begin{tabular}{lccc}
\toprule
Coefficient & $u_{i-1}$ & $u_{i}$ & $u_{i+1}$\\
\midrule
Nine point stencil & $-\dfrac{1}{2h_{R}}$ & $\dfrac{1}{R_{i}}$ &
$\dfrac{1}{2h_{R}}$\\
SBP & $-\dfrac{1}{2h_{R}}+\dfrac{1}{2R_{i}}$ & 0 &
$\dfrac{1}{2h_{R}}+\dfrac{1}{2R_{i}}$\\
Difference & $\dfrac{1}{2R_{i}}$ & $-\dfrac{1}{R_{i}}$ & $\dfrac{1}{2R_{i}}$\\
\bottomrule
\end{tabular}
\end{table}
Multiplying the difference by $\ii n/R_{i}$ and the cylindrical row
weight $R_{i}\,\Delta R\,\Delta Z$ and then adding the result to the
corresponding nine point difference matrix columns makes the weighted coefficients
consistent with the SBP operator. Differences in the treatment of the
radius in the radial finite difference also affect the radial coupling
and diagonal blocks of the toroidal equation and the block that couples
$E_{R}$ into the $Z$ equation. The same correction procedure applies
to these blocks.

\subsubsection{FLR2 discretization in the core}

This section aims to retain the second-order FLR expansion (FLR2) of the global
kinetic dielectric tensor integral within the SBP layer. In the toroidal equilibrium magnetic
field approximation, $E_{\varphi}$ is the parallel electric field and
$E_R$ and $E_Z$ are the perpendicular components. The parallel wavenumber
is $k_{\parallel}=n/R$. We use the same cylindrically weighted
inner product on the poloidal cross section for the gyromotion, magnetic
pumping and mixed terms.
\begin{equation}
a_{FLR2}(v,E)=a_{\sigma\delta}(v,E)+a_{MP}(v,E)+a_{MX}(v,E)+a_{corr}(v,E),
\label{eq:aflr2}
\end{equation}
The first three terms in Eq.~(\ref{eq:aflr2}) describe the ion
gyromotion term, electron magnetic pumping and the electron mixed term,
respectively. The correction $a_{corr}$ accounts for
derivatives of the radius and plasma coefficients introduced by
integration by parts on the poloidal cross section, so that the weak form
represents the same continuum operator as the $(R,Z)$ strong form in the
core. Appendix~B gives the kinetic definitions of the coefficients and the assumptions of the model
\cite{brambilla1999,jaeger2001,alava1992,swanson2003}.

\paragraph{The $\sigma$ and $\delta$ terms}
The second-order ion gyromotion term contains a gradient term for
each perpendicular electric field component and a polarization coupling
between the two components. The coefficient $\sigma$ multiplies the
gradient contribution. The coefficient $\delta$ weights the polarization coupling
between the two perpendicular components. In the strong form, the product of the coefficient and the field gradient appears as a divergence; therefore, we approximate this product on the faces shared by neighbouring nodes. For
$a\in\{\sigma,\delta\}$, the discrete gradient pairing is
\begin{equation}
K_{a}=G_{R}{}^{\Hh}\diag(W_{R}a_{face_{R}})G_{R}+G_{Z}{}^{\Hh}\diag(W_{Z}a_{face_{Z}})G_{Z},
\label{eq:iongradient}
\end{equation}
Here $G_{R}$ and $G_{Z}$ map nodal values to face gradients, $a_{face}$
averages the neighbouring nodal coefficients, and $W_{R}$ and $W_{Z}$ supply
the corresponding cylindrical quadrature weights. $K_{\sigma}$ corresponds to the same-component gradient terms
in $E_R$ and $E_Z$. The polarization coupling
contributes $-\ii K_{\delta}$ to the $R$ equation through $E_{Z}$ and
$+\ii K_{\delta}$ to the $Z$ equation through $E_{R}$, preserving the
opposite signs of the two gyrotropic couplings.

The scalar operator in strong form is
$L_{a}u=-\partial_{R}(a\,\partial_{R}u)-\partial_{Z}(a\,\partial_{Z}u)$.
Integration by parts with the test function $R\,v^{*}$ differentiates $R$ as well as
$v^{*}$. The term
$\int_{\Omega_{S}}a\,v^{*}\partial_{R}u\,\dd R\,\dd Z$ is therefore absorbed into
$a_{corr}$ so that the weak volume term represents the original $(R,Z)$
divergence.

\paragraph{Electron magnetic pumping}
The parallel wave magnetic field drives electron magnetic pumping (MP).
With the $e^{-\ii\omega t}$ convention, Faraday's law yields
$q(E)=\partial_{Z}E_{R}-\partial_{R}E_{Z}=\ii\omega\mu_{0}H_{\varphi}$.
In the toroidal field approximation, $H_{\varphi}$ represents the
parallel wave magnetic field. Therefore, the MP weak form pairs the toroidal components of the curl
of the perpendicular test and trial fields.
\begin{equation}
a_{MP}(v,E)=2\int_{\Omega_{S}}\lambda_{e0}\,q(v)^{*}q(E)\,R\,\dd R\,\dd Z.
\label{eq:mp}
\end{equation}
Both perpendicular derivatives contribute to the same toroidal curl, so we evaluate
them at the same cell centre before multiplying. By expanding the product of
curls in Eq.~(\ref{eq:mp}), we obtain two same-component terms and two cross terms whose
signs are opposite to those of the same-component terms.
\begin{equation}
A_{MP,RR}=2G_{ZC}{}^{\Hh}W_{\lambda}G_{ZC}\quad
A_{MP,ZZ}=2G_{RC}{}^{\Hh}W_{\lambda}G_{RC},
\end{equation}
\begin{equation}
A_{MP,RZ}=-2G_{ZC}{}^{\Hh}W_{\lambda}G_{RC}\quad
A_{MP,ZR}=-2G_{RC}{}^{\Hh}W_{\lambda}G_{ZC},
\end{equation}
Here $G_{RC}$ and $G_{ZC}$ are the radial and vertical derivative
matrices at cell centres. $W_{\lambda}$ includes the cylindrical
quadrature weights and the coefficient $\lambda_{e0}$. Integration by
parts transfers derivatives from $v$ to $R\lambda_{e0}q(E)$. The
correction $a_{corr}$ in Eq.~(\ref{eq:aflr2}) compensates for the terms
generated by differentiating $R$ and $\lambda_{e0}$, because
$\lambda_{e0}$ lies outside the derivative in the strong form. This yields
the perpendicular contributions
$-2\lambda_{e0}\partial_{Z}q(E)$ and
$+2\lambda_{e0}\partial_{R}q(E)$ to the $R$ and $Z$ equations,
respectively.

\paragraph{Electron mixed term}
The electron mixed term (MX) couples $E_{\varphi}$ to the parallel wave
magnetic field through $q(E)$. The weak form pairs the parallel electric
field on either the trial or the test side with the toroidal curl on the
other side. Both pairings use the coefficient $\zeta_{e0}k_{\parallel}$.
\begin{equation}
a_{MX}(v,E)=-\int_{\Omega_{S}}\zeta_{e0}k_{\parallel}\left[q(v)^{*}E_{\varphi}+v_{\varphi}^{*}q(E)\right]R\,\dd
R\,\dd Z.
\label{eq:mx}
\end{equation}
The first pairing combines the parallel trial field with the curl of the
perpendicular test field. The second combines the curl of the perpendicular
trial field with the parallel test field. By expanding the signed radial and
vertical derivatives in $q$, we obtain
\begin{equation}
A_{MX,R\varphi}=-D_{Z}{}^{\Hh}WK_{\zeta}\quad
A_{MX,Z\varphi}=D_{R}{}^{\Hh}WK_{\zeta},
\label{eq:mx-perp}
\end{equation}
\begin{equation}
A_{MX,\varphi R}=-WK_{\zeta}D_{Z}\quad A_{MX,\varphi Z}=WK_{\zeta}D_{R},
\label{eq:mx-par}
\end{equation}
Since the local parallel wavenumber varies with radius, the diagonal matrix
$K_{\zeta}$ uses the value of $\zeta_{e0}k_{\parallel}$ at each node.
\begin{equation}
K_{\zeta}=\diag\!\left(\frac{n\zeta_{e0}}{R}\right).
\end{equation}
Eqs.~(\ref{eq:mx-perp}) and~(\ref{eq:mx-par}) give the contribution of the parallel field to the perpendicular equations and the
contribution of the perpendicular field to the parallel equation, respectively.
For a fixed toroidal mode, $Rk_{\parallel}=n$ is constant. The
radius factor therefore cancels with the parallel wavenumber when
integrating by parts in $R$. In the $R$ equation, the volume term in
Eq.~(\ref{eq:mx}) is $k_{\parallel}\partial_{Z}(\zeta_{e0}E_{\varphi})$; in the
$Z$ equation it is $-k_{\parallel}\partial_{R}(\zeta_{e0}E_{\varphi})$; and in
the $\varphi$ equation it is $-k_{\parallel}\zeta_{e0}q(E)$. These are
the three mixed terms in the core strong form.

The electron coefficients used above are
\begin{equation}
\lambda_{e0}=-\frac{1}{2}\frac{\omega_{pe}^{2}}{|\Omega_{e}|^{2}}\left(\frac{v_{th,e}}{c}\right)^{2}x_{0e}\,Z(x_{0e}),\quad
\zeta_{e0}=\frac{1}{2}\frac{\omega_{pe}^{2}}{\tilde{\omega}|\Omega_{e}|^{2}}\left(\frac{v_{th,e}}{c}\right)^{2}x_{0e}^{2}\,Z'(x_{0e}),
\end{equation}
where $x_{0e}=\tilde{\omega}/(k_{\parallel}v_{th,e})$, and $v_{th,e}$,
$\omega_{pe}$, $\Omega_{e}$ and $Z$ are defined in Appendix~B.

\subsubsection{Nine point--SBP inner interface and cross-interface blocks}
\label{sec:inner}
At the inner interface, the two discretizations share all three electric field components at each
common node. Let $I$ contain the unshared nine point difference interior nodes and
let $S$ contain the SBP-layer nodes, including the shared nodes. The
permutation $P$ maps node ordering to component ordering, so the FLR2
matrix in node ordering is
\begin{equation}
A_{FLR2}=P^{\Hh}A_{FLR2,\mathrm{block}}P,
\label{eq:Pmat}
\end{equation}
Here $A_{FLR2,\mathrm{block}}$ is the FLR2 matrix in component ordering,
before the permutation $P$.
The off-diagonal blocks $A_{IS}$ and $A_{SI}$ couple the field values
across the inner interface. We count couplings between shared nodes
once, in the SBP diagonal block. The core equations are
\begin{equation}
\begin{bmatrix}A_{II}&A_{IS}\\ A_{SI}&A_{SS}^{\mathrm{SBP}}\end{bmatrix}
\begin{bmatrix}u_{I}\\ u_{S}\end{bmatrix}=
\begin{bmatrix}b_{I}\\ b_{S}\end{bmatrix}.
\end{equation}
Near the inner interface, we assemble Eq.~(\ref{eq:acurl}) using the
nodes and edges needed by the cross-interface differences. Swapping the
test and trial fields conjugates the curl inner product, so the two
cross-interface curl blocks satisfy
\begin{equation}
A_{SI}^{\mathrm{curl}}=(A_{IS}^{\mathrm{curl}})^{\Hh}.
\end{equation}
For the FLR2 operator, $I_{\Gamma}$ denotes the interior rows whose
nine point difference or SBP stencil involves nodes in $S$. We assemble the
cylindrically weighted weak form matrix $F$ from
Eq.~(\ref{eq:aflr2}) on the nodes, edges and cells needed by these rows
and the layer. Both off-diagonal blocks and the layer block come from $F$.
Within $A_{II}^{\mathrm{FLR2}}$, rows in $I_{\Gamma}$ also come from
$F$, while the other rows retain the weighted nine point difference strong form.
\begin{equation}
A_{IS}^{\mathrm{FLR2}}=F_{IS},\quad A_{SI}^{\mathrm{FLR2}}=F_{SI},\quad
A_{SS}^{\mathrm{FLR2}}=F_{SS},
\end{equation}
Here $F_{IS}$, $F_{SI}$ and $F_{SS}$ are the corresponding blocks of $F$.
\begin{equation}
(A_{II}^{\mathrm{FLR2}})_{p,:}=
\begin{cases}
(F_{II})_{p,:} & p\in I_{\Gamma}\\
(W_{9}L_{FLR2}^{9})_{p,I} & p\in I\setminus I_{\Gamma}
\end{cases}.
\end{equation}
Here $L_{FLR2}^{9}$ is the strong form FLR2 operator of the nine point difference stencil and the
weight of node $p$ in $W_{9}$ is $R_{p}\,\Delta R\,\Delta Z$. The local
dielectric tensor couples components only at the same node. The total core
matrix is
\begin{equation}
A_{c}=A_{curl,c}+A_{mass,c}+A_{FLR2,c}.
\end{equation}
Here $A_{curl,c}$, $A_{mass,c}$ and $A_{FLR2,c}$ are the core curl, mass and
FLR2 matrices, respectively.

\subsubsection{Finite element discretization of the edge}

Because the edge geometry includes the first wall, the antenna and the conformal
interface with the core, we use an unstructured triangular mesh that follows these
boundaries and resolves the fields in the antenna region. Lowest-order
N\'ed\'elec elements represent the in-plane field and ensure its
tangential continuity across element edges. Each edge degree of freedom
is the line integral of the in-plane tangential field along the oriented
edge \cite{nedelec1980}.
\begin{equation}
E_{RZ}\in V_{h}^{RZ}\subset\mathrm{H}(curl;\Omega_{e}),
\end{equation}
The toroidal line element is $R\,\dd\varphi$, so the toroidal contribution
to the electric field line integral is $E_{\varphi}R\,\dd\varphi$.
Lowest-order $H^{1}$ nodal elements represent the coefficient of
$\dd\varphi$ \cite{shiraiwa2017epj,jin1993}.
\begin{equation}
u_{\varphi}=R\,E_{\varphi}.
\label{eq:toroidal-dof}
\end{equation}
To use the same interface flux pairing as the SBP layer, we test
Eq.~(\ref{eq:maxwell}) over $\Omega_{e}$ with the cylindrical measure and
integrate by parts. The left-hand side contains the curl and dielectric
volume terms. The right-hand side contains the volume excitation from
the antenna current and the natural interface term $b_{\Gamma,e}$.
\begin{equation}
\begin{aligned}
\int_{\Omega_{e}}&\left[(\nabla_{n}\times v)^{*}\cdot(\nabla_{n}\times
E)-k_{0}{}^{2}v^{*}\cdot\varepsilon_{r}E\right]R\,\dd R\,\dd Z\\
&=\ii\omega\mu_{0}\int_{\Omega_{e}}v^{*}\cdot J\,R\,\dd R\,\dd
Z-b_{\Gamma,e}(v,E).
\end{aligned}
\label{eq:edge-weak}
\end{equation}
The natural interface term uses the common tangential test function.
At $\Gamma$, the outward normal $\hat{n}_{e}$ points from the edge into the
core. After averaging over the toroidal angle, the term is
\begin{equation}
b_{\Gamma,e}(v,E)=\int_{\Gamma}v^{*}\cdot[\hat{n}_{e}\times(\nabla_{n}\times
E)]\,R\,\dd s.
\end{equation}
Both the curl and dielectric terms can couple in-plane and toroidal
components. By grouping the in-plane and toroidal trial and test fields,
we obtain the edge matrix as
\begin{equation}
A_{e}=\begin{bmatrix}A_{tt}&A_{t\varphi}\\ A_{\varphi t}&A_{\varphi\varphi}\end{bmatrix}.
\end{equation}
Here the subscripts $t$ and $\varphi$ denote the in-plane and toroidal
components, respectively.
The edge uses a cold plasma dielectric tensor. In component order
$(R,\varphi,Z)$ and with a toroidal equilibrium field, $\varepsilon_P$ is the parallel
dielectric component, $\varepsilon_S$ is the diagonal perpendicular component, and $\varepsilon_D$ couples the
two perpendicular components gyrotropically \cite{swanson2003}.
\begin{equation}
\varepsilon_{r,cold}=
\begin{bmatrix}
\varepsilon_S & 0 & -\ii \varepsilon_D\\
0 & \varepsilon_P & 0\\
\ii \varepsilon_D & 0 & \varepsilon_S
\end{bmatrix},
\end{equation}
The species plasma frequency $\omega_{ps}$ sets the scale of the
dielectric contribution. The signed cyclotron frequency $\Omega_s$
locates the resonance and fixes the sign of the species contribution to
$\varepsilon_D$. With the $e^{-\ii\omega t}$ convention, we include collisions
through the complex frequency $\tilde{\omega}=\omega+\ii\nu$. The
coefficients are
\begin{equation}
\varepsilon_S=1-\sum_{s}\frac{\omega_{ps}^{2}}{\tilde{\omega}^{2}-\Omega_{s}^{2}},
\end{equation}
\begin{equation}
\varepsilon_D=\sum_{s}\frac{\omega_{ps}^{2}\Omega_{s}}{\tilde{\omega}\left(\tilde{\omega}^{2}-\Omega_{s}^{2}\right)},
\end{equation}
\begin{equation}
\varepsilon_P=1-\sum_{s}\frac{\omega_{ps}^{2}}{\tilde{\omega}^{2}},\quad\tilde{\omega}=\omega+\ii\nu.
\end{equation}

At a perfect electric conductor (PEC) wall, the tangential electric field
vanishes; surface charges and currents are induced accordingly. On an axisymmetric wall,
the toroidal direction lies in the tangent plane, so the boundary
condition is
\begin{equation}
n\times E=0,\quad E_{\varphi}=0.
\label{eq:pec}
\end{equation}
The tangential trace of the test field also vanishes at the wall, so
the natural boundary pairing there is zero. By contrast, on the core--edge interface,
the test trace can be nonzero, and the fields on both sides determine
the interface term in Eq.~(\ref{eq:edge-weak}).

\subsection{Curved interface geometry and tangential traces}

\begin{figure}[htbp]
\centering
\includegraphics[width=0.55\textwidth]{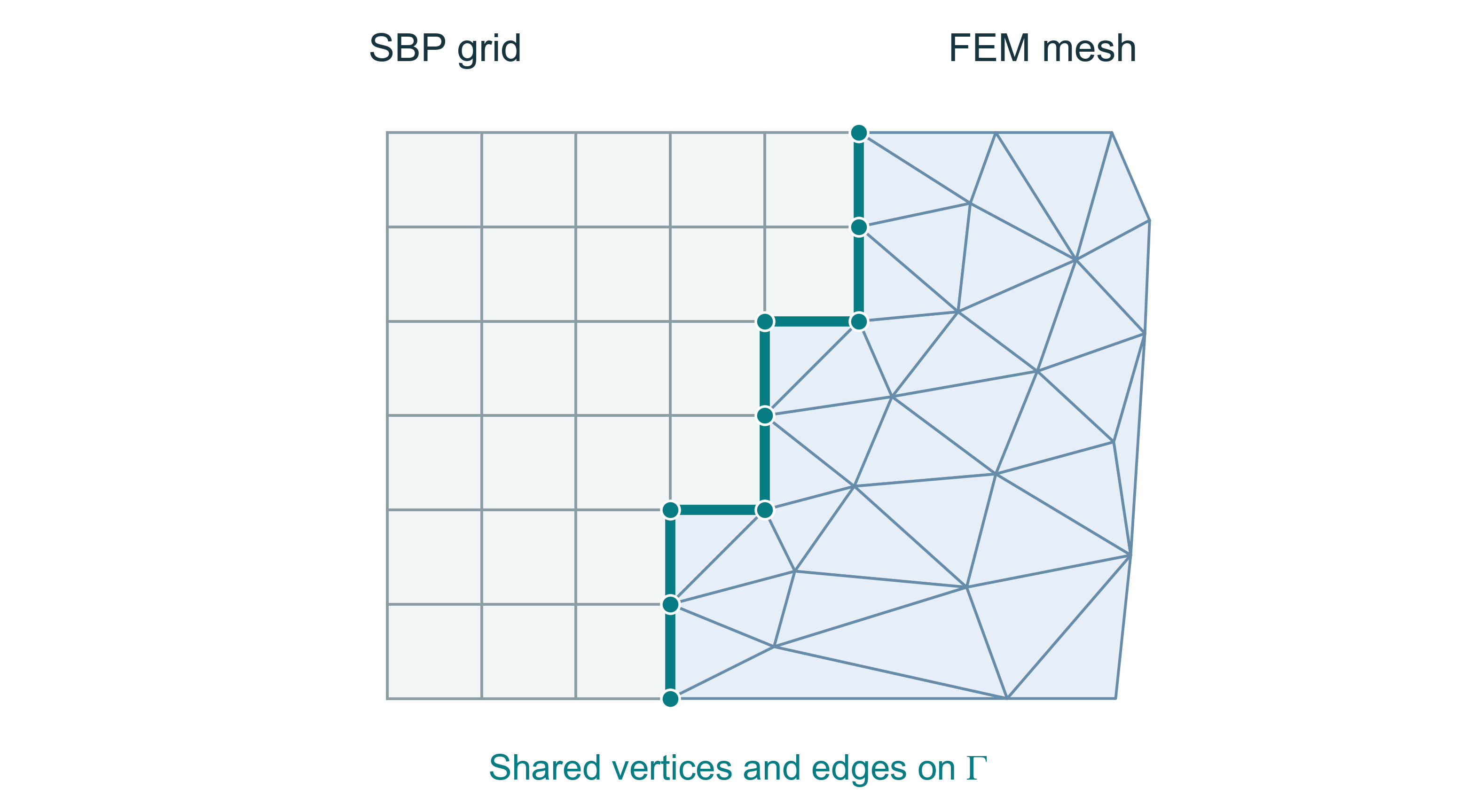}
\caption{Local geometry of the conformal interface between the rectangular
SBP grid and the triangular finite element mesh. Thick lines mark shared
edges and dots mark shared vertices.}
\label{fig2}
\end{figure}

The rectangular SBP grid and the triangular finite element mesh share
vertices and edges on the curved coupling interface $\Gamma$
(Fig.~\ref{fig2}). We assign a common orientation to each shared edge
for the line integral of the in-plane tangential electric field.

The other tangential component is the toroidal electric field
$E_{\varphi}$. The SBP nodes provide it directly. At the finite element
nodes, Eq.~(\ref{eq:toroidal-dof}) gives it as $u_{\varphi}/R$.
Section~\ref{sec:trace} describes the interface pairing.

\subsection{Common trace space and global coupling matrix equation}
\label{sec:trace}

On each interface edge $e_{j}$, the N\'ed\'elec degree of freedom
is the line integral of the in-plane tangential electric field. To express the
integral in the common orientation, set $\sigma_{j}=+1$ if the local
orientation agrees with the common orientation and $\sigma_{j}=-1$ otherwise.
\begin{equation}
t_{j}^{RZ}=\sigma_{j}\int_{e_{j}}E_{RZ}\cdot\dd\bm{\ell}.
\end{equation}
We impose continuity of the toroidal electric field in weak form.
We interpolate the toroidal electric field on each side with the linear
nodal basis functions $N_{j}$ on $\Gamma$ and project the interpolants onto
$N_i$. On the finite element side, the resulting trace is
\begin{equation}
t_{\varphi,i}=\int_{\Gamma}N_{i}E_{\varphi}^{\mathrm{h}}\,\dd
s=\int_{\Gamma}N_{i}\left[\sum_{j}N_{j}\frac{u_{\varphi,j}}{R_{j}}\right]\dd s.
\end{equation}
On the SBP side, the same interpolation and integration use the nodal
values $E_{\varphi,j}$. Since both sides use the same test functions, matching
the toroidal traces is equivalent to matching the two sets of moments against
the common basis.
The full trace vector collects the poloidal integrals and toroidal
moments.
\begin{equation}
t=\begin{bmatrix}t_{RZ}\\ t_{\varphi}\end{bmatrix}.
\label{eq:trace-vector}
\end{equation}
The SBP identity in Eq.~(\ref{eq:sbp2}) separates the weighted second
derivative into a volume term and an endpoint term. For the
two-dimensional curl--curl operator, contributions on shared edges
cancel. The outer boundary of the SBP layer leaves a natural term on
$\Gamma$ paired with the tangential test field. The cold curl boundary
term of the core and the finite element term from
Eq.~(\ref{eq:edge-weak}) are, respectively,
\begin{equation}
\int_{\Gamma}v_{c}{}^{*}\cdot\left[\hat{n}_{c}\times(\nabla_{n}\times
E_{c})\right]R\,\dd s,\quad
\int_{\Gamma}v_{e}{}^{*}\cdot\left[\hat{n}_{e}\times(\nabla_{n}\times
E_{e})\right]R\,\dd s.
\end{equation}
Here $\hat{n}_{c}$ and $\hat{n}_{e}$ are the outward unit normals of the core
and edge, respectively.
Let $u_{c}$ and $u_{e}$ denote the discrete electric fields, and let
$C_{c}$ and $C_{e}$ map them to the tangential traces in
Eq.~(\ref{eq:trace-vector}). In the absence of an independent interface
source, the two outward normals point in opposite directions. A single Lagrange
multiplier $\lambda$ represents the natural boundary contribution on
the common tangential trace with opposite signs on the two sides. Its
pairing with the test fields is
\begin{equation}
(C_{c}v_{c})^{\Hh}\lambda-(C_{e}v_{e})^{\Hh}\lambda.
\end{equation}
Therefore, the adjoints $C_{c}^{\Hh}$ and $-C_{e}^{\Hh}$ map this dual quantity back
to the two sets of field equations. Together with tangential trace
continuity, we obtain the global saddle-point system as
\cite{rylander2000,benzi2005}.
\begin{equation}
\begin{bmatrix}A_{c}&0&C_{c}^{\Hh}\\ 0&A_{e}&-C_{e}^{\Hh}\\ C_{c}&-C_{e}&0\end{bmatrix}
\begin{bmatrix}u_{c}\\ u_{e}\\ \lambda\end{bmatrix}=
\begin{bmatrix}b_{c}\\ b_{e}\\ 0\end{bmatrix}.
\label{eq:kkt}
\end{equation}
Here $b_{c}$ and $b_{e}$ collect the source terms in the core and edge,
respectively.
The third block row of Eq.~(\ref{eq:kkt}) requires the inner product
of the trace difference with every test vector $\mu$ to vanish.
The two traces are therefore equal component by component.
\begin{equation}
C_{c}u_{c}-C_{e}u_{e}=0.
\end{equation}
The outer wall satisfies the PEC condition in Eq.~(\ref{eq:pec}).

\subsection{Field comparison metrics}

Let $\mathbf{q}$ and $\mathbf{q}^{\mathrm{ref}}$ be vectors of the same complex field component from
the coupled and reference solutions, sampled at the same points with
the same normalization. The common sampling weights $W_q$ define the inner product
\begin{equation}
\langle a,b\rangle_{q}=a^{\Hh}W_{q}b,\quad\|a\|_{q}^{2}=\langle a,a\rangle_{q}.
\end{equation}
We define the complex-field correlation coefficient as
\begin{equation}
\rho_{q}=\frac{|\langle \mathbf{q},\mathbf{q}^{\mathrm{ref}}\rangle_{q}|}{\|\mathbf{q}\|_{q}\|\mathbf{q}^{\mathrm{ref}}\|_{q}}.
\end{equation}
The peak ratio is
\begin{equation}
\eta_{q}=\frac{\max_{i}|\mathbf{q}_{i}|}{\max_{i}|\mathbf{q}_{i}^{\mathrm{ref}}|}
\end{equation}
The root-mean-square (RMS) amplitude ratio is
\begin{equation}
\eta_{q,\mathrm{RMS}}=\frac{\|\mathbf{q}\|_{q}}{\|\mathbf{q}^{\mathrm{ref}}\|_{q}}.
\end{equation}
Both solutions use the same sampling weights. These quantities measure
the differences between the coupled and reference solutions.

\section{Benchmarks with rectangular and circular cross sections}
\label{sec:benchmarks}

\subsection{Rectangular interface benchmark}

The rectangular interface has a constant normal on each side. We use
this geometry to compare the coupled nine point difference--SBP--FEM solution
against a nine point difference reference computed over the entire computational domain under the same cold plasma
conditions. Both cases use a frequency of 37~MHz, $n=16$,
$\nu/\omega=0.01$ and the same rectangular PEC wall. The coupled case
uses a six-layer SBP region along the perimeter of the
$101\times161$-node core. Two radially localized vertical line sources
lie at $R=1.7311$~m and are centred at $Z=\pm0.30$~m. Each source is
0.50~m long and has a cosine-squared current profile. Their integrated
currents are $+0.28385$~A and $-0.28385$~A, respectively. Within 45~mm
outside the interface, the electron density decreases from
$2.0\times10^{18}$~m$^{-3}$ to $3.0\times10^{17}$~m$^{-3}$.

\begin{figure}[htbp]
\centering
\includegraphics[width=0.95\textwidth]{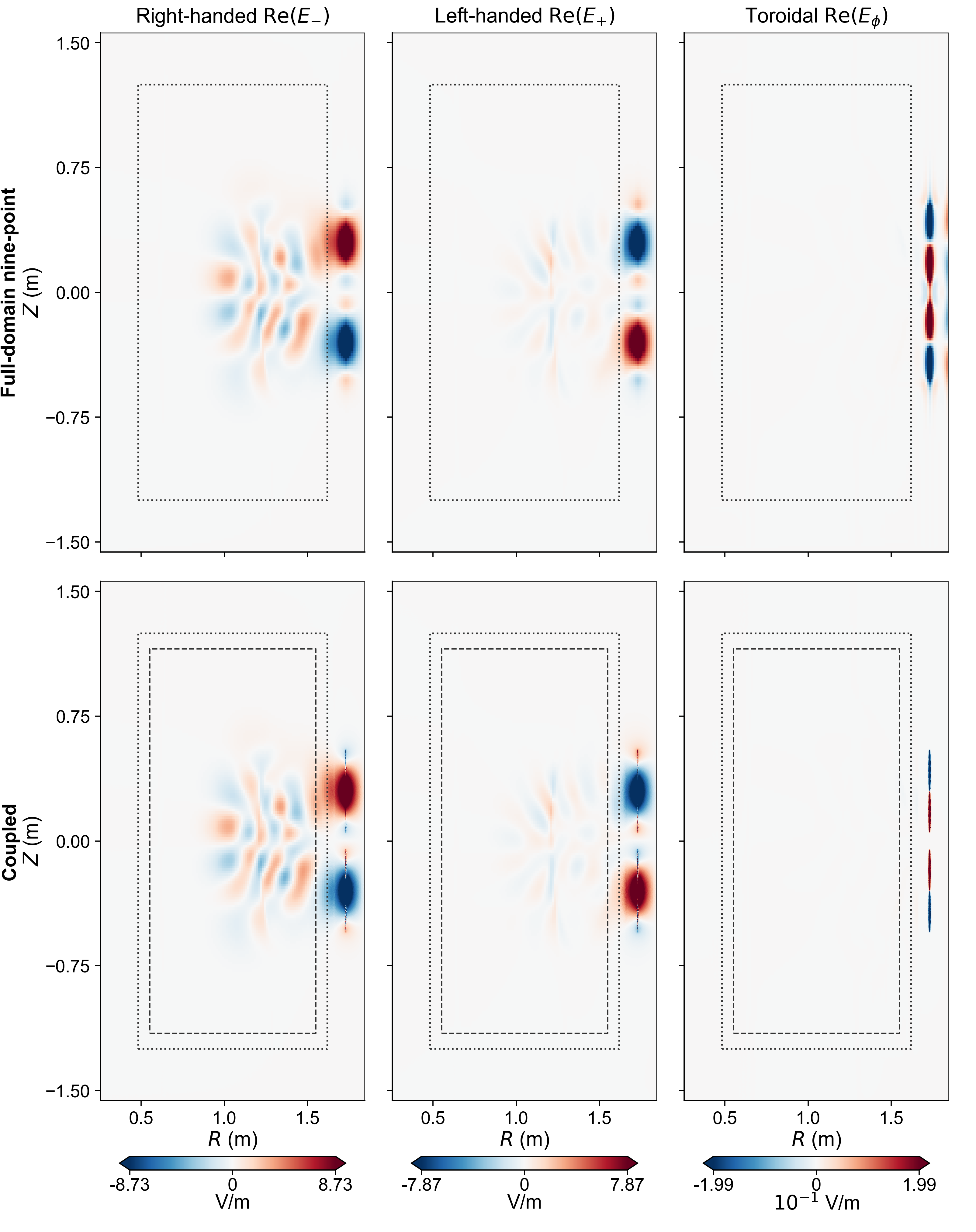}
\caption{Real parts of the electric field components in the rectangular
benchmark. Upper row: nine point difference reference over the entire computational domain;
lower row: coupled solution. Columns: right-hand, left-hand and toroidal
components, respectively. Dotted and dashed lines
mark the SBP--FEM and nine point difference--SBP interfaces, respectively.}
\label{fig3}
\end{figure}

We define the right- and left-hand circularly polarized components as
$E_{\mp}=(E_{R}\mp\ii E_{Z})/\sqrt{2}$ and compare the complex fields
at 16{,}261 common core nodes using $R$ as the sampling weight. For the
right-hand, left-hand and toroidal components ($q=R,L,\varphi$, respectively),
the correlation coefficients $\rho_q$ are 0.99994, 0.99960 and 0.96733. The peak
ratios $\eta_q$ are 1.007, 0.999 and 1.005, and the RMS amplitude ratios
$\eta_{q,\mathrm{RMS}}$ are 1.003, 1.001 and 1.059. The real parts over the full computational domain are
compared in Fig.~\ref{fig3}.

In the common core, the coupled solution reproduces the three-component
complex field distribution of the nine point difference solution over the entire computational domain.

\subsection{Circular cross section interface benchmark}

In the circular plasma benchmark, the nine point finite difference
FLR2 solution and the SBP finite difference FLR2 solution are compared at 37~MHz and
$n=18$. Both cases retain
second-order ion FLR terms and electron MP and MX terms. The electron
and ion temperatures are 5~keV, and the ion mixture is 5\% hydrogen and
95\% deuterium. The magnetic axis is at $(R,Z)=(1.85,0)$~m, the
on-axis magnetic field is 2.50~T, and the plateau electron density is
$5.0\times10^{19}$~m$^{-3}$.

\begin{figure}[htbp]
\centering
\includegraphics[width=0.95\textwidth]{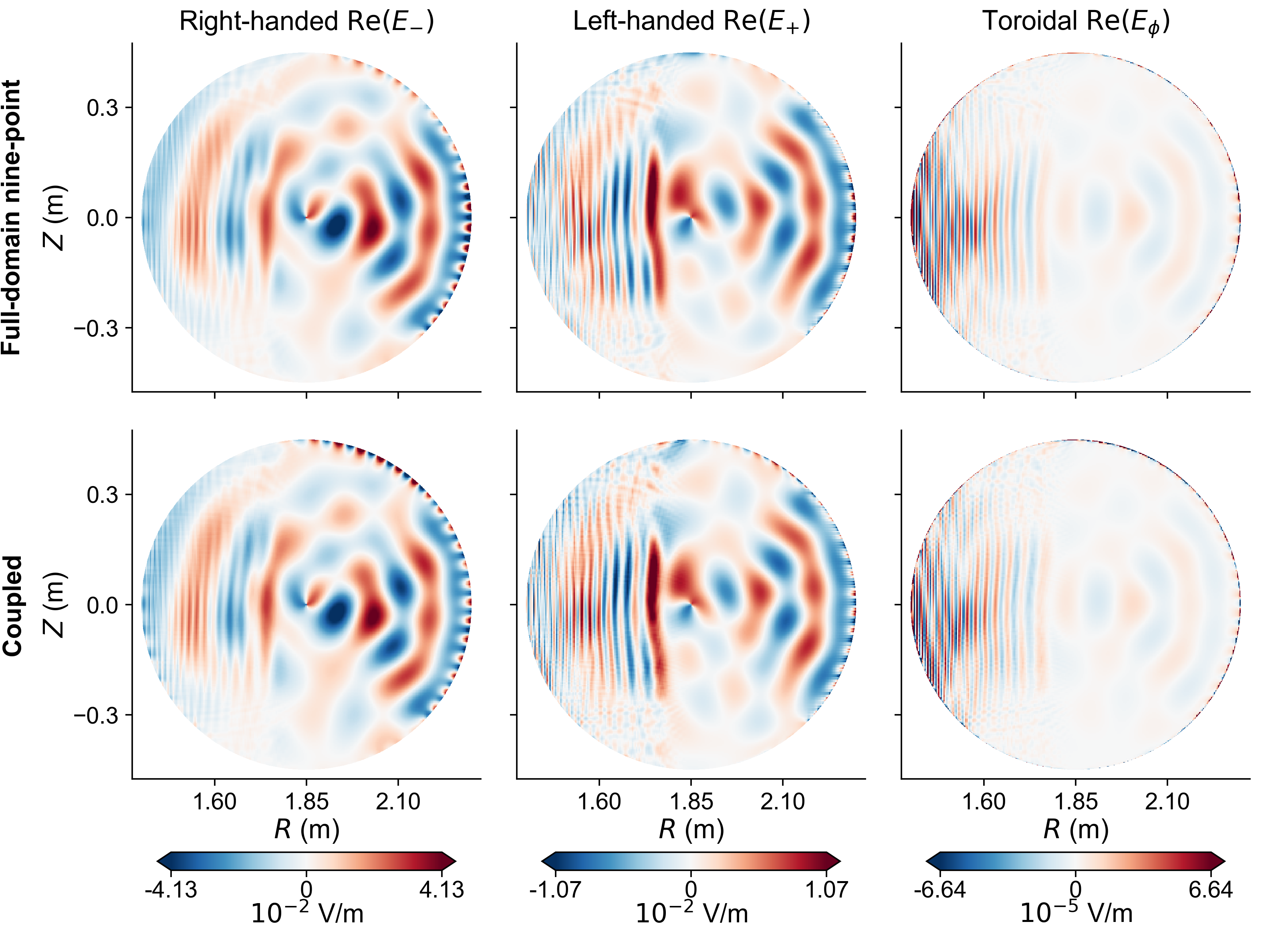}
\caption{Real parts of the electric field components in the circular
benchmark inside the antenna radius ($r\le0.4491$~m). Upper row: nine point
difference FLR2 reference over the entire computational domain; lower row: coupled
solution. Columns: right-hand, left-hand and toroidal components, respectively.}
\label{fig4}
\end{figure}

Both simulations use the same $301\times301$ grid and a rectangular
PEC wall at $R=1.30$--$2.40$~m and $Z=-0.55$--$0.55$~m. Both cases
use a poloidal arc antenna with 91 source points at radius
$r=0.4491$~m, with $r$ measured from the magnetic axis. The real parts of the
fields inside this radius are compared in Fig.~\ref{fig4}.

We interpolate the coupled complex field bilinearly onto the reference
grid and then evaluate $E_{\pm}=(E_{\psi}\pm\ii E_{\theta})/\sqrt{2}$ in
the same flux coordinates for both solutions. The comparison uses the
28{,}625 common nodes in the plateau ($r\le0.35$~m), weighted by $R$.
For the right-hand, left-hand and toroidal components ($q=R,L,\varphi$,
respectively), the correlation coefficients $\rho_q$ are 0.995, 0.982 and 0.948,
the peak ratios $\eta_q$ are 0.966, 1.085 and 0.821, and the RMS amplitude
ratios $\eta_{q,\mathrm{RMS}}$ are 0.995, 0.974 and 0.891. In this benchmark, the coupled solution reproduces the right- and left-hand wave
trains of the nine point difference FLR2 solution in the high density
plateau. The RMS amplitude differences for these two components are
below 3\%.

\section{Global wave field in the EAST configuration}
\label{sec:east}

\subsection{Equilibrium, density, D-shaped interface and antenna source}

\begin{figure}[htbp]
\centering
\includegraphics[width=0.55\textwidth]{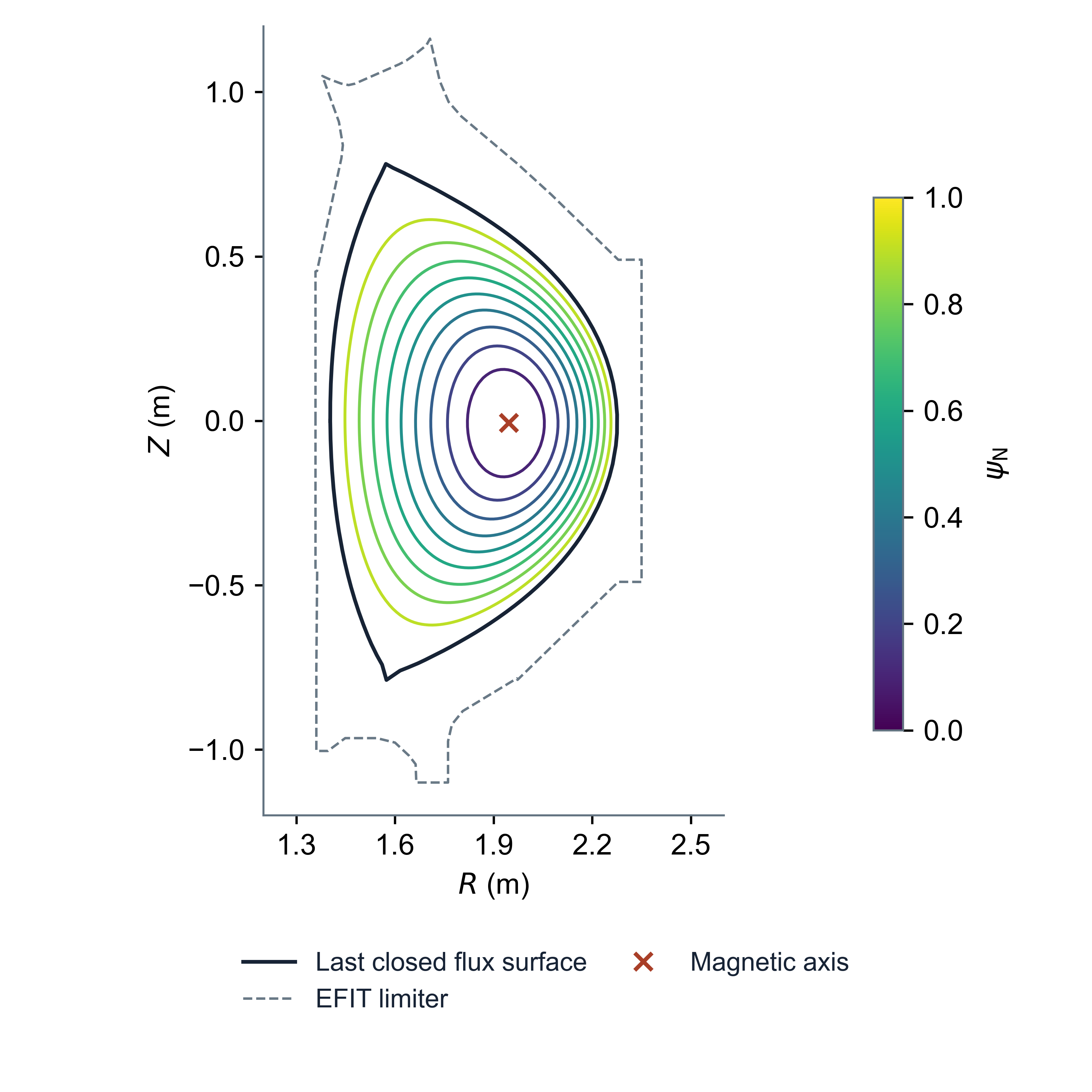}
\caption{EFIT equilibrium for EAST shot 112519 at 4.500~s. Coloured contours
show the normalized poloidal flux; the solid line, dashed line and cross mark
the last closed flux surface, the EFIT limiter and the magnetic axis,
respectively.}
\label{fig:east-efit}
\end{figure}

We use the EFIT equilibrium of EAST shot 112519 at 4.500~s and the TRANSP
profiles at the same time \cite{xu2026}. This time lies in the fourth
interval analyzed by Xu et al.; the 37~MHz ICRF power is about 2.3~MW, and
this frequency covers the minority hydrogen fundamental and the deuterium
second harmonic resonances. Figure~\ref{fig:east-efit} shows the poloidal
flux surfaces at this time.

Table~\ref{tab1} lists the main settings of the single toroidal mode
calculation. The core contains hydrogen, deuterium and carbon species and
uses the FLR2 dielectric model. The minority hydrogen density is about
2.70\% of the electron density, its temperature is set to the local thermal
deuterium temperature, and the beam deuterium density is merged into the
thermal deuterium component. The core resonance frequency is evaluated from
$|B_{\varphi}|$, and the parallel wavenumber is $k_{\parallel}=n/R$. The edge
uses the cold Stix dielectric tensor; beyond the last closed flux surface,
the outermost profile samples are used. The coupling interface is the D-shaped
flux surface at normalized poloidal flux $\psi_N=0.90$ and is surrounded by
a 24-layer SBP region.

\begin{figure}[htbp]
\centering
\includegraphics[width=0.55\textwidth]{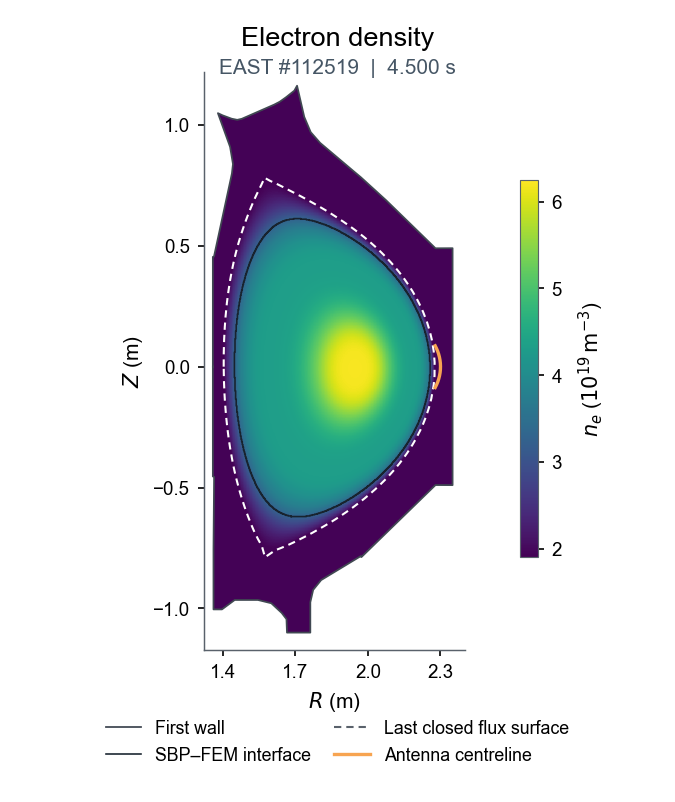}
\caption{Electron density for EAST shot 112519 at 4.500~s. The colour scale
is in units of $10^{19}$~m$^{-3}$. The first wall, last closed flux surface,
SBP--FEM coupling interface and antenna centreline are overlaid.}
\label{fig:east-density}
\end{figure}

Figure~\ref{fig:east-density} shows the electron density used in the core and
edge. The toroidal field $B_{\varphi}$ is used to evaluate the species
cyclotron frequencies in the core.

The antenna is represented by 91 source points with the same phase on a circular arc
spanning a poloidal angle from $-0.5$ to $+0.5$~rad; the radial and arc
envelope widths are 4~mm and 8~mm, respectively. The field is normalized by
the current of this numerical source.

\begin{table}[htbp]
\caption{Excitation, discretization and boundary conditions for EAST shot
112519 at 4.500~s. The 24-layer SBP region surrounds the core interior and
separates it from the edge finite element mesh.}
\centering
\begin{tabular}{lp{0.61\textwidth}}
\toprule
Parameter & Value\\
\midrule
Frequency & 37~MHz\\
Toroidal mode number & $n=+18$\\
Core grid & $\Delta R=\Delta Z=1.25$~mm, 491{,}447 effective nodes including the SBP layer\\
Coupling interface & D-shaped flux surface at normalized poloidal flux $\psi_N=0.90$, with a 24-layer SBP region\\
Edge mesh & 536{,}183 vertices and 1{,}064{,}962 triangles\\
Antenna & Finite width poloidal arc current source, centre
$(R,Z)=(2.12,0)$~m and radius 0.18~m\\
Dielectric model & FLR2 in the core and cold Stix in the edge\\
Outer boundary & PEC\\
\bottomrule
\end{tabular}
\label{tab1}
\end{table}

\subsection{Left-hand electric field and cyclotron resonance}

\begin{figure}[htbp]
\centering
\includegraphics[width=0.62\textwidth]{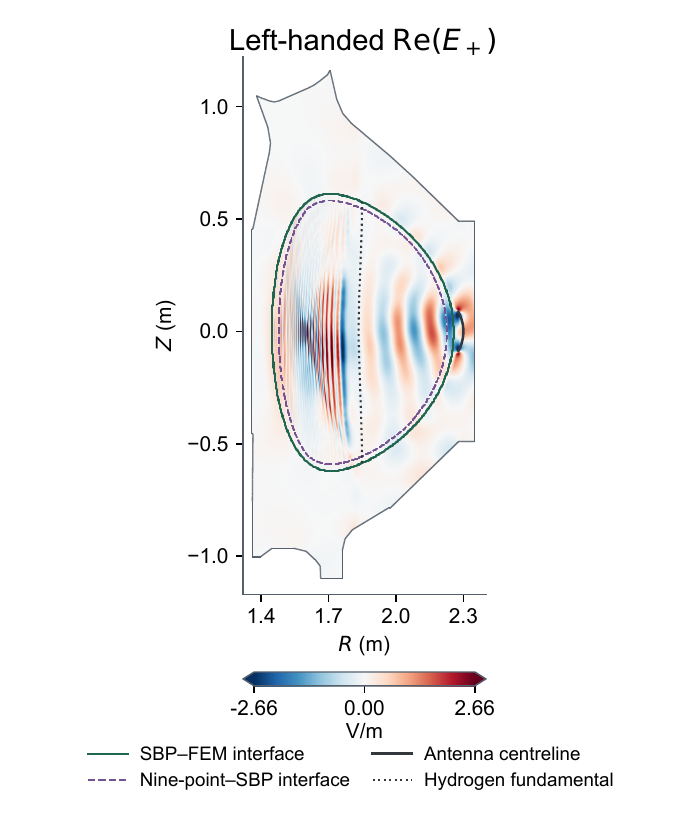}
\caption{Real part of the left-hand circular electric field for EAST shot
112519 at 4.500~s (37~MHz, toroidal mode number $+18$) on the 1.25~mm core and SBP grid. The symmetric colour
limits, $\pm2.66$~V/m, are set by the 99.5th percentile of the absolute real
field over the core and SBP grid; the dotted curve marks the hydrogen
fundamental resonance.}
\label{fig:east-lh}
\end{figure}

Figure~\ref{fig:east-lh} shows the real part of the left-hand electric field,
$\mathrm{Re}(E_+)$. With the $e^{-\ii\omega t}$ convention and a
negative toroidal field, $E_+=(E_R+\ii E_Z)/\sqrt{2}$ rotates in the same
direction as the positive ions. The left-hand field extends from the
low-field-side antenna across the coupling interface into the core. In the
present field approximation, the hydrogen fundamental resonance layer lies
near the midplane at $R\approx1.83$~m.

At the high-field side of the resonance layer, the radial scale of the field
structure is markedly shorter than that of the launched fast wave; this
short-scale structure corresponds to mode conversion from the fast wave to
the ion Bernstein wave. These results show that the FD-FEM-FD coupling framework
can describe antenna excitation, edge propagation and core mode conversion in
a single frequency domain equation, and can simulate the all domain ICRF wave
field and mode conversion.

\section{Conclusions}
\label{sec:conclusions}

We formulate a single frequency domain Maxwell problem that combines a
finite difference discretization of the second-order FLR expansion of the
global kinetic dielectric tensor integral for the hot core plasma with a
finite element weak form discretization that accommodates the edge geometry.
The SBP property links the core volume terms to the natural boundary
contribution. On the common interface, the tangential traces are continuous
and their dual fluxes balance.

In the rectangular benchmark, we verify the agreement between the finite difference
discretization over the entire computational domain and the hybrid discretization under the same physical
conditions. In the circular cross section benchmark, we test the validity of the core SBP
discretization of the second-order FLR expansion of the global kinetic
dielectric tensor integral. We apply the FD-FEM-FD discretization
to ICRF simulation in an actual experimental device configuration.

Table~\ref{tab2} lists the computational times for the three coupled cases: the rectangular interface benchmark, the circular cross-section benchmark, and the EAST shot 112519 case. For each case, the table reports the finite element matrix assembly time, the global matrix assembly time, and the solution time.

\begin{table}[htbp]
\caption{Finite element matrix assembly, global matrix assembly and solution times for the three coupled cases.}
\centering
\begin{tabular}{lccccc}
\toprule
Case & $f$ (MHz) & $n$ & \shortstack{Finite element matrix\\assembly time\\(s)} &
\shortstack{Global matrix\\assembly time\\(s)} & \shortstack{Solution time\\(s)}\\
\midrule
Rectangle & 37.0 & 16 & 510.9 & 0.13 & 314.7\\
Circular cross section & 37.0 & 18 & 138.7 & 0.14 & 87.1\\
EAST shot 112519 (1.25~mm) & 37.0 & +18 & 474.0 & 887.0 & 625.7\\
\bottomrule
\end{tabular}
\label{tab2}
\end{table}

Edge finite element assembly takes the longest of the three reported stages
in the rectangular and circular benchmarks. Global matrix assembly takes the
longest in the 1.25~mm EAST case. The rectangular and circular cases use the
MATLAB sparse direct solver on one CPU thread. The EAST case uses 16 MPI
processes for finite element assembly and the MUMPS solve, and four MATLAB
workers for nine-point and SBP assembly. The EAST global assembly time covers
core and coupling assembly. Its solution time includes MUMPS setup and
back-substitution with the residual check. A separate symbolic-analysis run
took 44.1~s. We plan to further optimize the parallel implementation
for finer meshes.

The present model is two-dimensional, with a single toroidal mode and a
perfectly conducting wall. We plan to extend the coupling method first to
three dimensions in a straight cylinder and then further to a three-dimensional
tokamak configuration.

The coupled system incorporates antenna excitation, the edge density
profile and the hot core dielectric tensor with kinetic and nonlocal
effects in a single equation. It yields the all domain wave field from
the antenna near field to the core resonance layer and thereby provides a basis
for studying the effects of edge conditions on antenna coupling and
core power deposition.

\ack{The authors thank Hua Yang, Wei Zhang, Yangbo Lou, and Lihua Zheng.}

\funding{This work was supported by the National MCF Energy R\&D Program of China (Grant No.2025YFE03000100)}

\appendix
\section{Component matrices of the cold Maxwell operator on the poloidal
cross section}

To identify the geometric terms and couplings between components on the
poloidal cross section, we expand the curl pairing in Eq.~(\ref{eq:acurl})
in component order $(R,\varphi,Z)$. Let $v_{h}$ and $e_{h}$ be the discrete
test field and electric field in that order. The pairing is
\begin{equation}
a_{curl,h}(v_{h},e_{h})=v_{h}{}^{\Hh}A_{curl,block}\,e_{h}.
\end{equation}
The curl pairing in each direction uses the cylindrical norm
$W=\mathsf{H}\mathcal{R}$. The diagonal blocks are formed by products within the same
component. The paired off-diagonal blocks are formed by products of derivatives
of different components.
\begin{equation}
A_{11}=K_{Z}+M_{m}\quad A_{22}=K_{Z}+K_{R}{}^{\varphi}\quad A_{33}=K_{R}+M_{m},
\end{equation}
\begin{equation}
A_{13}=-D_{Z}{}^{\Hh}WD_{R}\quad A_{31}=A_{13}{}^{\Hh},
\label{eq:cold-rz}
\end{equation}
\begin{equation}
A_{21}=-\ii\,n(\mathcal{R}^{-1}D_{R}\mathcal{R})^{\Hh}\mathsf{H},\quad
A_{12}=A_{21}{}^{\Hh}.
\end{equation}
\begin{equation}
A_{23}=-\ii\,n\,D_{Z}{}^{\Hh}\mathsf{H},\quad A_{32}=A_{23}{}^{\Hh}.
\label{eq:cold-phiz}
\end{equation}
The superscript $\Hh$ denotes the conjugate transpose. $K_{R}$ and
$K_{Z}$ are the narrow-stencil gradient energies in the radial and
vertical directions. $K_{R\varphi}$ is the radial gradient energy of
the toroidal field on the poloidal cross section with cylindrical
weighting. The term $M_{m}=n^{2}\mathsf{H}\mathcal{R}^{-1}$ comes from the square
of the angular derivative for a single toroidal mode.
The off-diagonal blocks in Eqs.~(\ref{eq:cold-rz})--(\ref{eq:cold-phiz})
form conjugate-transpose pairs. To add the curl, dielectric and FLR2
forms on the same nodal basis, we use $P$ from Eq.~(\ref{eq:Pmat}).
\begin{equation}
A_{curl}=P^{\Hh}
\begin{bmatrix}
A_{11}&A_{12}&A_{13}\\
A_{21}&A_{22}&A_{23}\\
A_{31}&A_{32}&A_{33}
\end{bmatrix}
P.
\end{equation}
The local dielectric tensor acts on the electric field vector at each
node, and its off-diagonal entries couple the corresponding field
components. Let $\varepsilon_{h}$ denote the dielectric operator in
component order. The three components share the same cylindrically
weighted volume inner product, so $W_{3}=I_{3}\otimes W$. The matrix of
Eq.~(\ref{eq:mass}) in node ordering is
\begin{equation}
A_{mass}=-k_{0}{}^{2}P^{\Hh}W_{3}\varepsilon_{h}P.
\end{equation}

\section{FLR2 model and coefficients}

The second-order FLR expansion describes perpendicular nonlocal effects
arising from finite gyroradii and assumes $k_{\perp}\rho_{s}\ll1$. In the
toroidal equilibrium magnetic field approximation,
$k_{\parallel}=n/R$, which determines the resonance broadening
due to parallel thermal motion. The hot Stix tensor gives the local dielectric terms. The following coefficients enter the gradient and mixed
terms in Eq.~(\ref{eq:aflr2}).

\subsection{Second-order ion FLR coefficients}

To describe the wave resonance for each species $s$, we define the
collision-shifted complex frequency $\tilde{\omega}$, the signed
cyclotron frequency $\Omega_s$ and the thermal speed $v_{th,s}$.
\begin{equation}
\begin{aligned}
\tilde{\omega}&=\omega+\ii\nu,\quad
k_{\parallel}=\frac{n}{R},\quad\Omega_{s}=\frac{q_{s}|B_{\varphi}|}{m_{s}},\\
v_{th,s}&=\sqrt{\frac{2T_{s}}{m_{s}}},\quad\omega_{ps}^{2}=\frac{n_{s}q_{s}^{2}}{\varepsilon_{0}m_{s}}.
\end{aligned}
\end{equation}
Here $T_{s}$, $n_{s}$, $m_{s}$ and $q_{s}$ are the temperature, density, mass
and charge of species $s$; $c$ is the speed of light, $\omega$ the angular
frequency and $\nu$ the collision frequency.
The ratio of detuning from the $j$th harmonic to the frequency
broadening from parallel thermal motion is
$x_{j,s}=(\tilde{\omega}-j\Omega_{s})/(k_{\parallel}v_{th,s})$, with
$j=0,\pm1,2$. The plasma dispersion function $Z(x)$ is obtained by integration
over velocities along the magnetic field, and its derivative satisfies
$Z'(x)=-2[1+xZ(x)]$. The following two coefficients describe the two
classes of harmonic contributions to the second-order ion gyromotion
term.
\begin{equation}
\begin{aligned}
\lambda_{i}{}^{2}&=-\frac{1}{2}\sum_{i}\frac{\omega_{pi}{}^{2}}{|\Omega_{i}|^{2}}\left(\frac{v_{th,i}}{c}\right)^{2}x_{0i}\,Z(x_{2i}),\\
\rho_{i}{}^{2}&=\frac{1}{2}\sum_{i}\frac{\omega_{pi}{}^{2}}{|\Omega_{i}|^{2}}\left(\frac{v_{th,i}}{c}\right)^{2}\frac{\tilde{\omega}}{\tilde{\omega}+2\Omega_{i}}.
\end{aligned}
\end{equation}
Here $x_{0i}=x_{0,s=i}$ and $x_{2i}=x_{2,s=i}$.
\begin{equation}
\sigma=\frac{\lambda_{i}{}^{2}+\rho_{i}{}^{2}}{2},\quad\delta=\frac{\rho_{i}{}^{2}-\lambda_{i}{}^{2}}{2}.
\end{equation}
The superscript $^{2}$ denotes the expansion order. The magnitude
$|\Omega_i|$ appears in the denominator of the prefactor. The cyclotron
frequency $\Omega_i$ retains the charge sign in the resonance parameter
and in $\tilde{\omega}+2\Omega_i$. $\sigma$ and $\delta$ are obtained from the sum and difference combinations
of the two gyromotion coefficients, respectively. These correspond to the same-component gradient terms
and the gyrotropic cross terms in Eq.~(\ref{eq:iongradient}).
The electron response retains
the magnetic pumping and mixed terms
\cite{brambilla1999,alava1992,swanson2003}.

\subsection{Electron magnetic pumping and mixed terms}

The electron magnetic pumping and mixed terms depend on the parallel
phase velocity relative to the electron thermal speed. With
$x_{0e}=\tilde{\omega}/(k_{\parallel}v_{th,e})$, the coefficients
$\lambda_{e0}$ and $\zeta_{e0}$ are defined in Section~2.2.2.

\end{document}